# A Memory-Configurable Readout Architecture for High-Count-Rate Superconducting Nanowire Single-Photon Detectors

Dianpeng Wang,[1,2,3] Jiamin Xiong,[1,2] Jia Huang,[1,2] Hao Liu,[1,2,3] Haoji Wang,[1,2,3] Hongxin Xu,[1,2] Huiqin Yu,[1,2] Lixing You,[1,2,3] Hao Li,[1,2,3,] *

*[1]Shanghai Key Laboratory of Superconductor Integrated Circuit Technology, Shanghai Institute of Microsystem and Information Technology, Chinese Academy of Sciences, Shanghai 200050, China*

*[2]National Key Laboratory of Materials for Integrated Circuits, Shanghai Institute of Microsystem and Information Technology, Chinese Academy of Sciences, Shanghai 200050, China*

*[3]Center of Materials Science and Optoelectronics Engineering, University of Chinese Academy of Sciences, Beijing 100049, China*

*lihao@mail.sim.ac.cn

**Abstract**

High-throughput quantum-optical applications, such as quantum key distribution and deep-space laser communication, require superconducting nanowire single-photon detectors (SNSPDs) with high counting rates and low timing jitter. However, conventional AC-coupled readout introduces an additional electrical memory timescale, which can substantially exceed the intrinsic recovery time of the SNSPD. The resulting mismatch between the detector and readout dynamics leads to residual pulse responses and charge accumulation under successive detection events, potentially causing baseline fluctuations, operating-point instability, and degradation of timing performance. Here, we introduce a memory-configurable readout (MCR) architecture that treats the electrical memory time of the AC-coupled readout circuit as an independently configurable design parameter. By configuring the readout memory time to be comparable to the electrical recovery time of the nanowire, the MCR architecture reshapes the conventional quasi-unipolar readout pulse into a bipolar response with a pronounced negative-area component, suppressing charge accumulation and the associated baseline and bias-point drift at high count rates. Experimentally, the MCR architecture reduces the timing jitter from approximately 45 ps to 29 ps at 10 Mcps while maintaining nearly unchanged timing performance at low count rates. For a single SNSPD with a kinetic inductance of approximately 200 nH, the MCR readout enables a maximum measured count rate of 254 Mcps, at which the readout circuit is no longer the dominant limiting factor of the detector's count-rate capability. These results establish readout memory time as an independent design degree of freedom for high-count-rate SNSPDs and provide a circuit-design strategy for tailoring the temporal characteristics of the readout to the intrinsic recovery dynamics of the detector.

# 1. Introduction

Superconducting nanowire single-photon detectors (SNSPDs) have emerged as important devices for quantum information[1] and weak-light detection owing to their high detection efficiency[2-5], low dark-count rate[6, 7], high count-rate capability[8-11], and low timing jitter[12]. They have been widely used in applications including quantum computing[1], quantum key distribution[13], deep-space laser communication[14, 15], and dark-matter detection[16]. As the demand for high-throughput photon detection continues to increase in quantum communication and weak-light detection, SNSPDs are required not only to provide high detection efficiency and low timing jitter but also to maintain stable and linear counting responses under high photon flux. Therefore, extending the stable high-count-rate operating range of SNSPDs is essential for high-speed single-photon detection.

When an SNSPD is read out using a conventional AC-coupled circuit, the system involves two distinct electrical timescales. The first is the intrinsic electrical recovery time of the nanowire, $\tau_e$, which is primarily determined by the kinetic inductance of the SNSPD and the effective load resistance[17]. Typically on the nanosecond timescale, it characterizes the recovery of the nanowire bias current following a detection event. The second is the additional readout memory time, $\tau_{mem}$, introduced by the external AC-coupled network[18]. In conventional readout circuits, the network is generally designed to operate in an overdamped regime, where the readout memory time can be approximately expressed as $\tau_{mem} \approx R_L C_{tot}$, with $R_L$ denoting the effective load resistance and $C_{tot}$ the equivalent total coupling capacitance. Because a relatively large coupling capacitance is commonly used to maintain a sufficiently low lower cutoff frequency[19], the readout memory time can be substantially longer than the intrinsic electrical recovery time of the SNSPD. Consequently, the recovery of the readout circuit does not necessarily follow the recovery of the SNSPD itself. Even after the nanowire has substantially recovered, residual electrical responses from preceding detection events may remain in the readout circuit. At high count rates, the overlap of successive responses leads to charge accumulation and count-rate-dependent baseline variations[18, 20]. These variations can perturb the effective bias condition of the SNSPD, progressively narrow its stable operating range, degrade timing performance, and eventually induce premature latching. Thus, the additional electrical memory introduced by the external readout circuit can impose a limitation on high-count-rate operation beyond that associated with the intrinsic detector recovery.

Several approaches have been explored to improve the high-count-rate performance of SNSPDs. Kerman et al. investigated the nonlinear interaction between SNSPDs and their external readout circuits and demonstrated improved high-count-rate operation through modified readout configurations[20]. DC-coupled readout has also been implemented in NASA's deep-space optical communication project[14], although timing jitter remains an important consideration. Zhao et al. reduced the charging effect of the coupling capacitor and further improved the counting-rate performance [21]. This approach mitigates the influence of capacitor charging and discharging in AC-coupled readout, although it can also affect the signal amplitude and signal-to-noise ratio. Quasi-constant-voltage (QCV) biasing[22] suppresses latching by modifying the bias conditions of the SNSPD, whereas series attenuation[23] can reduce the perturbation induced by individual detection events and thereby increase the maximum count rate, at the expense of signal amplitude. More recently, parallel RL networks have also been employed to improve the transient response of high-speed SNSPD readout circuits[9, 24-28]. In general, QCV biasing and existing RL-based approaches primarily improve the transient operating conditions of SNSPDs by introducing additional current-discharge paths, thereby enhancing their resistance to latching. However, these approaches do not explicitly treat the additional electrical memory introduced by the external AC-coupled network as an independently configurable design parameter. Consequently, the interaction between long readout memory and successive detection events at high count rates can still result in residual-response accumulation, charge buildup, and baseline variations. An AC-coupled readout architecture that allows the readout memory timescale to be actively configured while suppressing the associated transient oscillations is therefore of considerable interest.

In this work, we develop a memory-configurable readout (MCR) architecture for high-count-rate SNSPD operation. The central concept is to treat the electrical memory time of the AC-coupled readout circuit as an independently configurable design parameter and to configure it toward the timescale of the intrinsic electrical recovery of the SNSPD. By reducing the coupling capacitance, the readout response is reshaped from a conventional quasi-unipolar waveform into a bipolar waveform with a pronounced negative-area component. This response promotes charge compensation over a shorter timescale and suppresses the cumulative baseline shifts associated with long-memory readout circuits. Reducing the coupling capacitance also changes the poles and damping characteristics of the readout network, potentially introducing transient ringing and overshoot in the SNSPD bias-current recovery. To maintain stable transient behavior, a series-RL damping branch is incorporated into the architecture. The coupling capacitance and RL branch thus serve complementary design functions: the former configures the readout memory, whereas the latter controls the transient damping and preserves stable bias-current recovery.

We experimentally investigate the basic detection characteristics, high-count-rate operating stability, timing performance, and maximum count rate of the MCR architecture. The proposed readout preserves the low-count-rate detection and timing performance while substantially suppressing the count-rate-dependent compression of the stable bias-current range. At approximately 10 Mcps, the timing jitter is reduced from approximately 45 ps with the conventional readout to 29 ps with the MCR readout. Furthermore, using a single SNSPD with a kinetic inductance of approximately 200 nH, we demonstrate a maximum measured count rate of 254 Mcps and a 3-dB count rate of 130 Mcps. Notably, the maximum count rate approaches the characteristic limit set by the nanowire's intrinsic electrical recovery time, estimated to be approximately 4 ns from its kinetic inductance and a 50 Ω load, corresponding to a count rate of approximately 250 Mcps. This result indicates that the MCR architecture can effectively remove the readout circuit as the dominant limitation, allowing the detector to operate close to its intrinsic recovery limit. These results establish readout memory time as an independent design degree of freedom and demonstrate a circuit-level approach for tailoring the temporal response of the readout to the intrinsic recovery dynamics of high-count-rate SNSPDs.

# 2. Memory-Configurable Readout Architecture

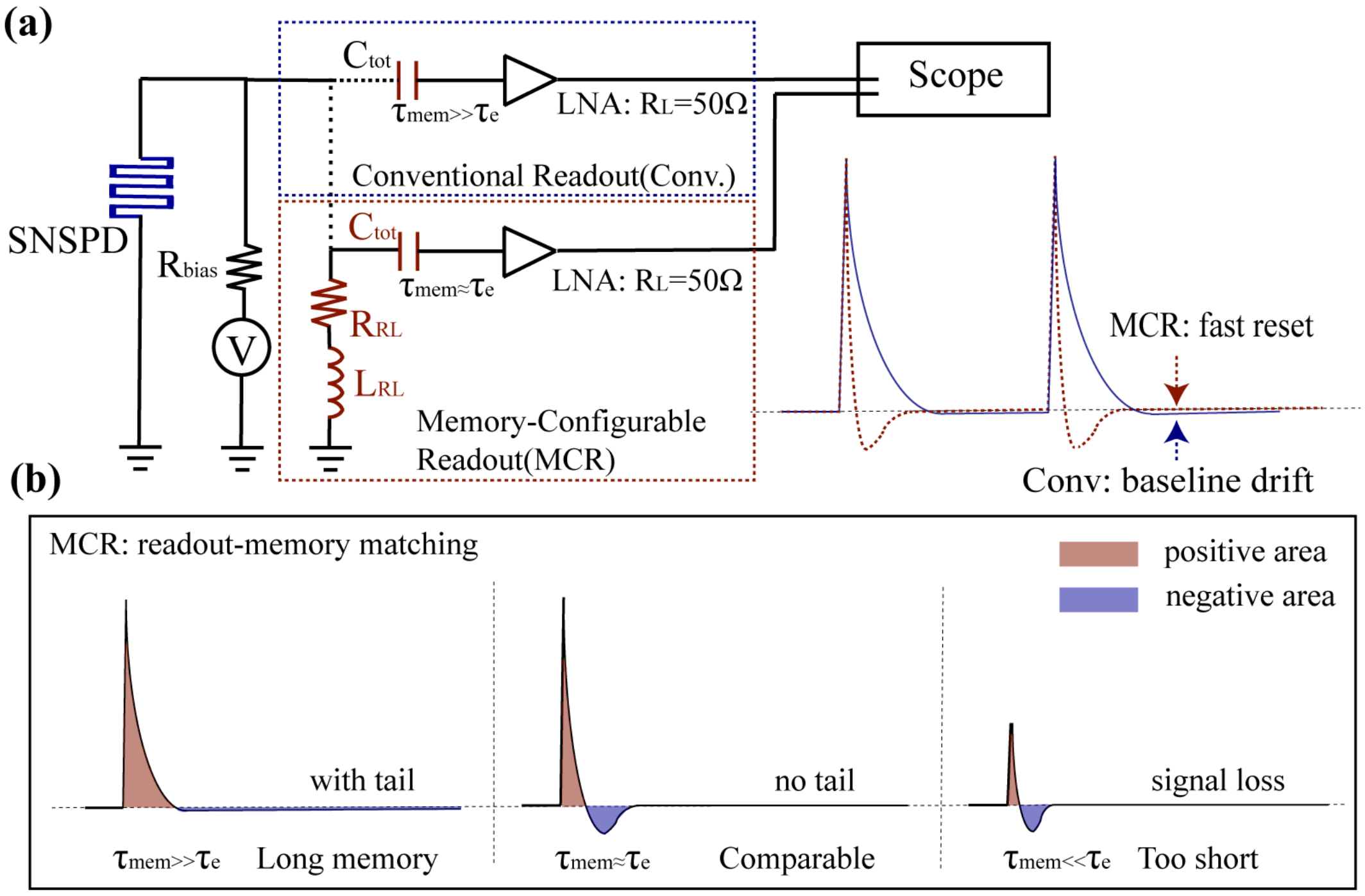

Fig. 1. Schematic of the memory-configurable readout (MCR) architecture and the concept of readout-memory matching. (a) Circuit configurations of the conventional AC-coupled readout (upper) and the MCR architecture (lower), together with their representative output responses under successive detection events. The conventional readout has a long electrical memory, resulting in residual pulse tails and baseline drift, whereas the MCR architecture shortens the readout memory and produces a bipolar response with a pronounced negative-area component, enabling faster baseline recovery. (b) Conceptual illustration of readout-memory matching. Three regimes are illustrated: a readout memory time much longer than the SNSPD electrical recovery time ($\tau_{mem} \gg \tau_e$), resulting in a prolonged pulse tail; comparable timescales ($\tau_{mem} \approx \tau_e$), yielding a bipolar response with effective charge compensation; and a readout memory time much shorter than the SNSPD electrical recovery time ($\tau_{mem} \ll \tau_e$), resulting in excessive signal attenuation.

Conventional AC-coupled readout circuits for SNSPDs typically employ a large coupling capacitor $C_{tot}$ to achieve a sufficiently low lower cutoff frequency and preserve the low-frequency components of the SNSPD electrical recovery pulse. In this work, a high-resistance biasing scheme is adopted to characterize the conventional readout configuration, as illustrated in the upper part of Fig. 1(a). This configuration is functionally equivalent to the commonly used bias-T readout, while avoiding additional coupling capacitors associated with the bias-T. The large coupling capacitance gives rise to a long electrical memory time, approximately determined by the product of the load resistance and the total coupling capacitance. Consequently, the output pulse exhibits a quasi-unipolar waveform with a prolonged decay tail.

At high count rates, the interval between successive detection events can become much shorter than the electrical memory time of the conventional readout circuit. As illustrated in Fig. 1(a), the residual pulse response from preceding detection events has not fully decayed when subsequent events occur. The resulting charge accumulation on the coupling capacitor produces a cumulative baseline shift, which modifies the effective bias condition of the SNSPD. This effect can progressively narrow the stable bias-current range, distort the detector response, and eventually induce premature latching. Therefore, the electrical memory of the external readout circuit can become an important limitation on high-count-rate operation, even when the intrinsic recovery dynamics of the nanowire would allow a higher detection rate.

To address this limitation, we propose a MCR architecture, shown in the lower part of Fig. 1(a). Rather than treating the electrical memory time as a fixed consequence of the low-frequency bandwidth requirement, the MCR architecture treats it as an independently configurable circuit parameter. This is achieved primarily by reducing $C_{tot}$, thereby shortening the readout memory time from the microsecond range toward the nanosecond range. Because the AC-coupled readout must satisfy charge balance, reducing the coupling capacitance causes the compensating component of the output response to appear over a shorter timescale. The conventional quasi-unipolar pulse is consequently reshaped into a bipolar waveform with a pronounced negative-area component. As illustrated in Fig. 1(a), this response allows the readout baseline to recover more rapidly between successive detection events, thereby suppressing cumulative charge accumulation and the associated baseline drift.

The design principle of the MCR architecture is further illustrated in Fig. 1(b), which highlights the relationship between the readout memory time $\tau_{mem}$ and the intrinsic electrical recovery time of the SNSPD, $\tau_e$. When $\tau_{mem}$ is much longer than $\tau_e$ , the readout response retains a prolonged tail, and residual signals from successive detection events can accumulate. When the two timescales are comparable, the compensating component of the bipolar response develops over a timescale consistent with the detector's electrical recovery, providing effective charge compensation while avoiding an unnecessarily long readout memory. In contrast, if $\tau_{mem}$ is made much shorter than $\tau_e$ , the readout circuit may excessively attenuate the detector response. Thus, the objective is not simply to minimize the readout memory time, but to configure it toward the intrinsic electrical recovery timescale of the SNSPD. This readout-memory matching provides the central design principle of the proposed architecture.

However, reducing $C_{tot}$ also changes the poles and damping characteristics of the readout network. In particular, the reduction in capacitance can drive the circuit from an overdamped toward an underdamped regime, introducing transient ringing in the output waveform and overshoot in the SNSPD bias-current recovery. Such transient behavior may perturb the detector's operating conditions and compromise stable operation. To address this issue, a series-RL damping branch is incorporated at the SNSPD node, as shown in the lower part of Fig. 1(a). The coupling capacitance and the RL branch perform complementary functions: the former configures the electrical memory time of the readout circuit, whereas the latter controls the transient damping and suppresses ringing and bias-current overshoot. The detailed circuit models and analytical design of the RL damping network are presented in the following section and the Supplementary Material.

The reduction in coupling capacitance shortens the electrical memory time of the readout circuit, but it also modifies the transient characteristics of the overall network. To investigate this effect, we first consider the readout circuit without the RL damping branch. The corresponding damping ratio can be expressed as (see the Supplementary Material for circuit model and derivation):

$$\zeta = \frac{R_L}{2}\sqrt{\frac{C_{\text{tot}}}{L_k}} \qquad (1)$$

where $L_k$ is the kinetic inductance of the SNSPD, $R_L$ is the output load, and $C_{tot}$ is the total coupling capacitance. The damping ratio decreases with decreasing $C_{tot}$ , indicating that shortening the readout memory progressively reduces the damping of the circuit. When the damping ratio falls below unity, the network becomes underdamped and exhibits oscillatory transient behavior. For the parameters considered here, the critical coupling capacitance is approximately 0.8 nF. Therefore, reducing $C_{tot}$ to the 100-pF range places the readout network well within the underdamped regime.

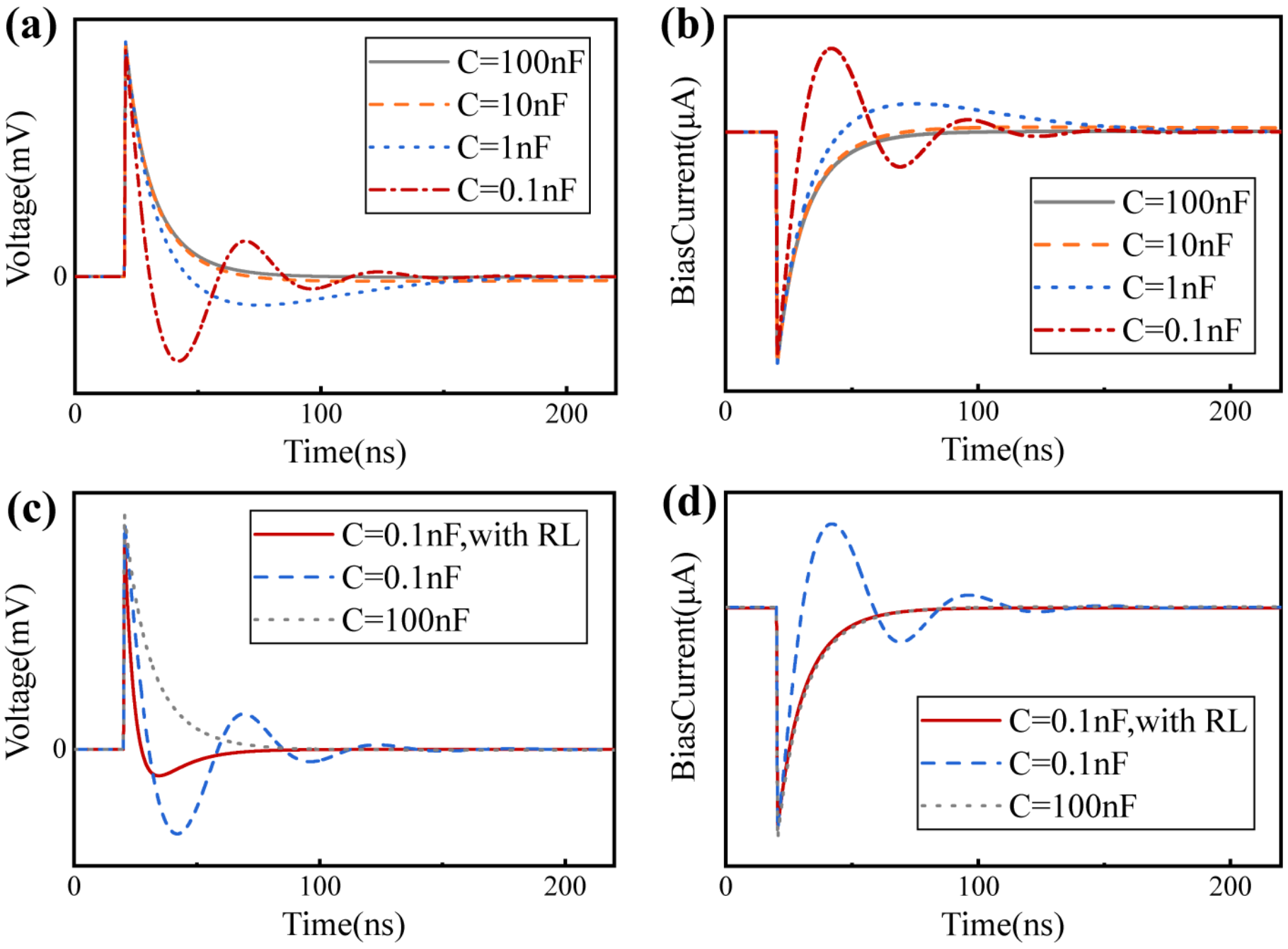

Fig. 2. Effect of the coupling capacitance and RL damping network on the transient response of the readout circuit. (a) Readout pulse waveforms for different coupling capacitances $C_{tot}$. Reducing $C_{tot}$ drives the readout network toward an underdamped regime, resulting in pronounced transient ringing. (b) Corresponding SNSPD bias-current recovery curves, showing the emergence of ringing and current overshoot as $C_{tot}$ decreases. (c) Readout pulse waveforms with and without the RL damping network for a reduced coupling capacitance, compared with the conventional readout using a large coupling capacitance. The RL network suppresses transient ringing and restores a well-damped bipolar response. (d) Corresponding SNSPD bias-current recovery curves, demonstrating that the RL network suppresses current overshoot while maintaining a recovery profile close to that of the conventional readout.

The resulting transient behavior is illustrated by the LTspice simulations[29] in Fig. 2(a) and 2(b). As $C_{tot}$ decreases, pronounced ringing develops in the readout pulse, accompanied by oscillations and overshoot in the SNSPD bias-current recovery. In particular, the transient bias current can exceed its nominal value during recovery. Such overshoot may perturb the detector operating point and compromise stable operation. These results indicate that reducing the coupling capacitance alone is insufficient to realize the MCR architecture: the associated transient damping must also be properly controlled. To address this issue, we introduce a series-RL damping branch and analytically determine its parameters to obtain a monotonic recovery of the SNSPD bias current. By requiring the bias current to recover from zero to its steady-state value without overshoot, the RL parameters can be determined as

$$\begin{cases} R_{\mathrm{RL}} = R_L \\ L_{\mathrm{RL}} = C_{\mathrm{tot}} R_L^2 \end{cases} \tag{2}$$

The complete derivation is provided in the Supplementary Material. Under the resulting design conditions, the poles introduced by the reduced coupling capacitance are canceled by the corresponding zeros of the RL network, leaving the intrinsic electrical recovery pole of the SNSPD as the only relevant pole governing its bias-current recovery: $s = -R_L/L_k$. Accordingly, for a step change in the bias current, the SNSPD current recovery is given by

$$I_{SNSPD}(t) = I_{\mathrm{bias}}\left(1 - e^{-tR_L/L_k}\right) \tag{3}$$

This analytical result shows that the RL network compensates for the additional transient dynamics introduced by the reduced coupling capacitance. Under the ideal circuit conditions, it suppresses the associated ringing and overshoot without changing the intrinsic electrical recovery time constant of the SNSPD, $\tau_e = L_k/R_L$. For the parameters considered in this work ($C_{\mathrm{tot}} = 100\,pF, L_k = 500\,nH$), the analytical design gives $R_{\mathrm{RL}} = 50\,\Omega$, $L_{\mathrm{RL}} = 250$ nH, in agreement with the values used in the LTspice simulations. The corresponding results are presented in Fig. 2(c) and 2(d). With the RL damping branch, the ringing in the readout waveform and the overshoot in the SNSPD bias-current recovery are both effectively suppressed. Importantly, although the MCR readout produces a distinctly bipolar output waveform, the SNSPD bias-current recovery remains essentially identical to that obtained with the conventional large-capacitance readout. The readout pulse amplitude is also maintained at a comparable level.

These results demonstrate that the two design elements of the MCR architecture can be independently assigned complementary functions. Reducing the coupling capacitance shortens the readout memory time and reshapes the output response, whereas the RL network compensates for the associated changes in transient damping. Consequently, the readout memory can be configured toward the intrinsic electrical recovery timescale of the SNSPD without introducing additional ringing or significantly perturbing its bias-current recovery dynamics.

# 3. Experimental Results

## 3.1. Basic detection and timing performance

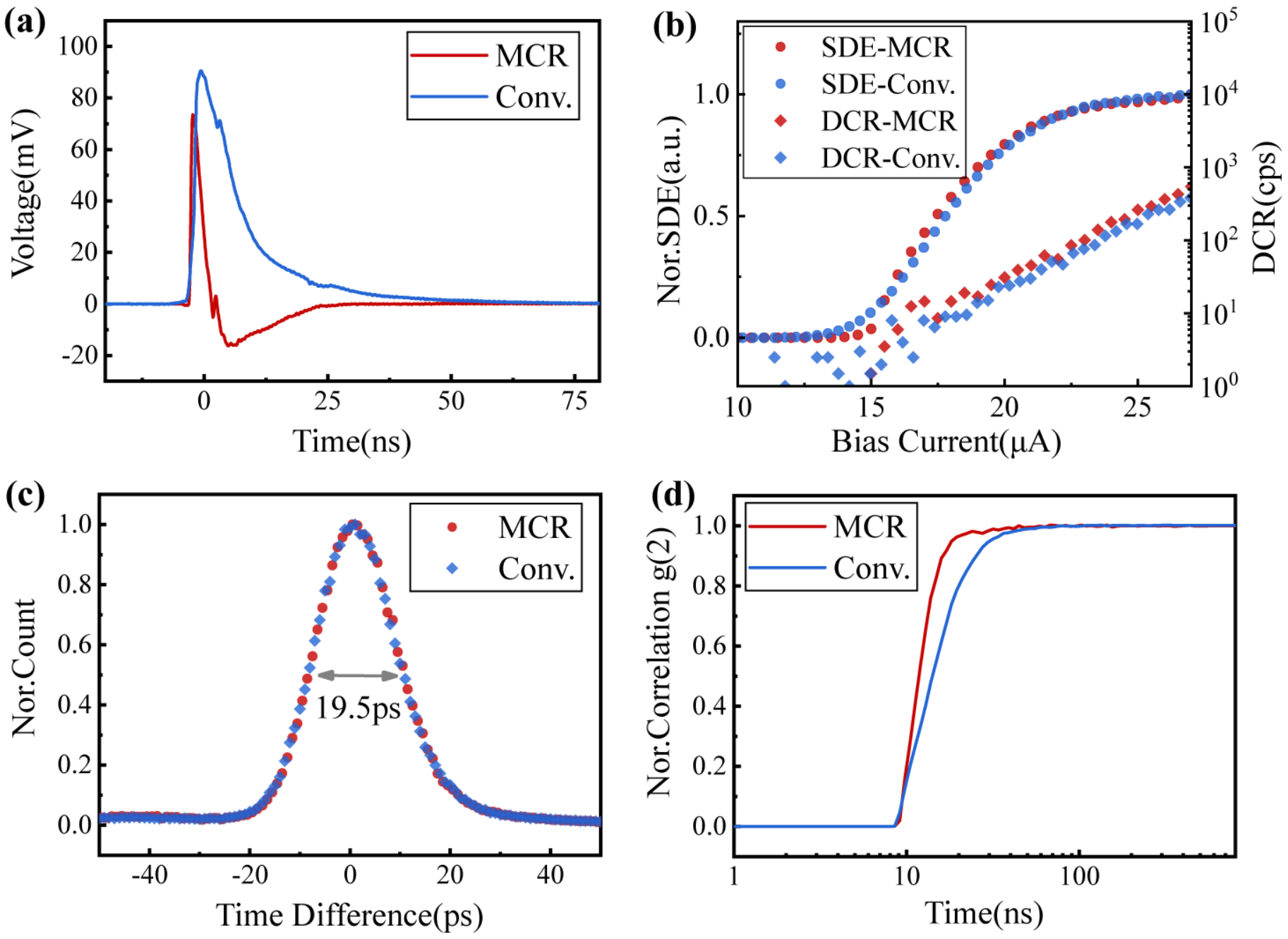

Fig. 3. Comparison of the basic performance of the MCR and conventional readout circuits. (a) Readout pulse waveforms. The MCR readout converts the quasi-unipolar pulse of the conventional circuit into a bipolar pulse with a pronounced negative-area component, with a pulse amplitude of approximately 81% of that of the conventional readout. (b) System detection efficiency (SDE) and dark-count rate (DCR) as functions of bias current. The two readout circuits exhibit nearly identical SDE and DCR characteristics. The small differences between the curves mainly arise from differences in the measurement temperature and ambient-light shielding conditions. (c) Timing jitter at a bias current of $25\ \mu A$. The MCR and conventional readout circuits exhibit nearly identical timing jitter. (d) Second-order correlation function $g^{(2)}$. Both readout configurations exhibit similar short-delay correlation behavior and converge to unity without an observable excess correlation peak. The MCR correlation function reaches unity slightly faster than that of the conventional readout.

We first characterized the basic performance of the conventional and MCR readout architectures using an SNSPD with a $12\mu m$ diameter active area. The detector was operated at a temperature of 0.85 K, and additional details of the experimental setup are provided in the Supplementary Material. As shown in Fig. 3(a), under the same bias-current condition, the MCR readout with the designed circuit parameters transforms the output waveform from the quasi-unipolar pulse of the conventional readout into a clearly bipolar waveform, accompanied by a moderate reduction in pulse amplitude. The measured MCR pulse amplitude is approximately 81% of that obtained with the conventional readout, whereas the circuit simulations in Fig. 2 predict negligible amplitude attenuation. This discrepancy is mainly attributed to the insertion loss introduced by the practical RL branch in the experimental circuit, which is not fully captured in the idealized circuit simulations.

Figure 3(b) compares the system detection efficiency (SDE) and dark-count rate (DCR) as functions of the bias current. The SDE and DCR curves obtained with the MCR readout are nearly identical to those obtained with the conventional readout. The small difference in SDE is attributed to the slightly different detector temperatures during the two measurements, while the variation in DCR is mainly associated with differences in the ambient-light shielding conditions. These results indicate that introducing the MCR network does not appreciably alter the basic detection characteristics of the SNSPD.

Figure 3(c) compares the timing jitter at a bias current of $25\ \mu A$. The MCR readout exhibits a timing jitter of 19.5 ps, which is nearly identical to that of the conventional readout. Although the MCR waveform has a moderately reduced pulse amplitude, its shortened electrical memory modifies the low-frequency response of the readout chain and suppresses low-frequency noise contributions. Consequently, no appreciable degradation in timing performance is observed.

Figure 3(d) compares the second-order correlation functions $g^{(2)}$ measured with the two readout architectures. Both curves exhibit a smooth recovery toward unity, without oscillatory features or anomalous deviations during the recovery process. This behavior is consistent with the SNSPD bias current recovers monotonically under the MCR readout, with no observable ringing or overshoot introduced by the reduced coupling capacitance. Notably, the correlation function measured with the MCR readout reaches unity slightly faster than that obtained with the conventional readout. This difference is attributed to the different effective loading conditions in the two configurations. In the MCR circuit, the resistance $R_{RL} \approx 51\Omega$ in the RL branch is larger than the effective input impedance ($R_L \approx 47\Omega$) of the RF amplifier. Consequently, the SNSPD experiences a larger effective load resistance during its bias-current recovery, resulting in a somewhat shorter effective recovery time.

Overall, these measurements demonstrate that the MCR architecture preserves the basic detection characteristics and low-count-rate timing performance of the SNSPD. Despite the substantially reduced coupling capacitance and the resulting change in the readout waveform, the detector maintains a smooth and monotonic bias-current recovery without observable ringing or overshoot. The slightly faster correlation recovery observed with the MCR readout is attributed to the different effective loading conditions in the practical circuit.

## 3.2. High-count-rate operation

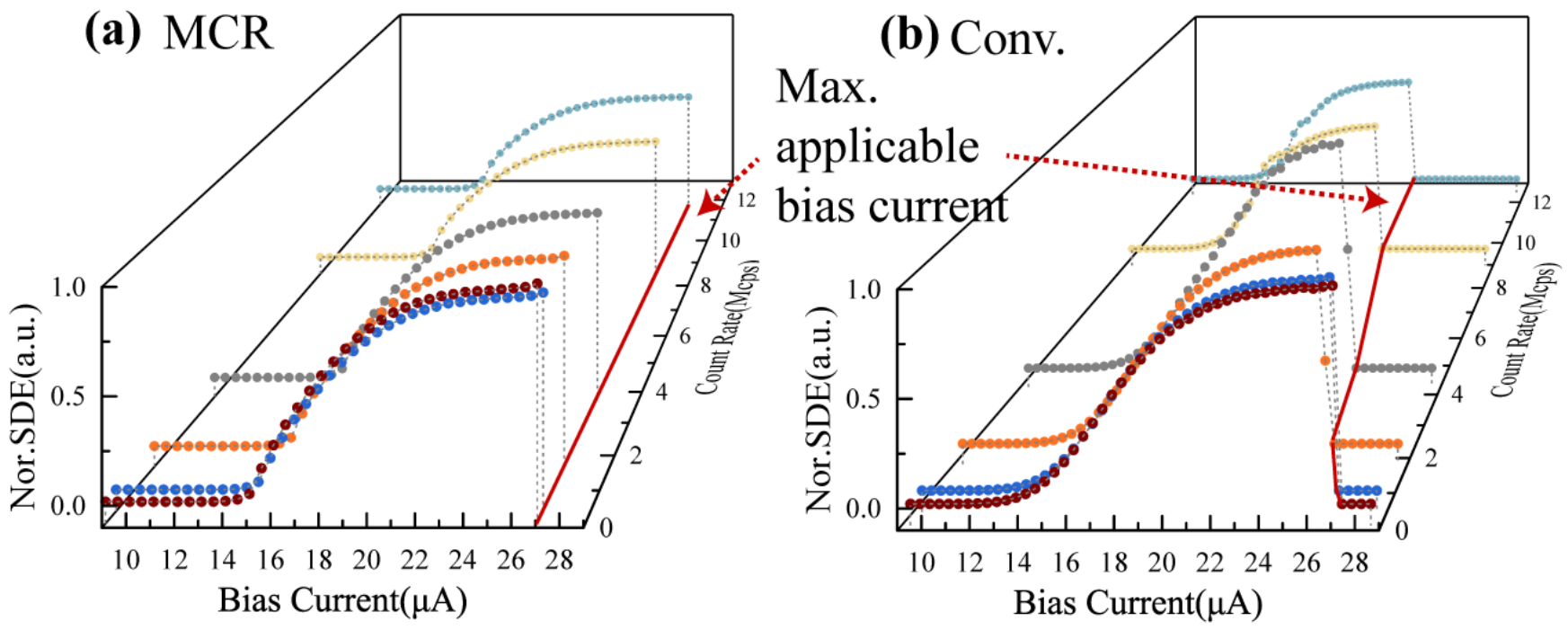

Fig. 4. Comparison of the SDE as a function of count rate for the MCR and conventional readout circuits. (a) MCR. The upper boundary of the SDE curves remains nearly unchanged as the count rate increases. The red line indicates the maximum applicable bias current under stable operating conditions at each count rate. (b) Conventional readout. The upper boundary of the SDE curves shifts progressively toward lower bias currents

with increasing count rate, as indicated by the red line, demonstrating a compression of the stable operating range.

We next investigated the influence of the readout architecture on SNSPD operation at high count rates by measuring the SDE as a function of bias current at different count rates. The results are summarized in Fig. 4. In Fig. 4(a), the SDE curves obtained with the MCR readout exhibit a nearly unchanged upper bias-current limit over the investigated count-rate range. The red line traces the maximum applicable bias current under stable operating conditions, which remains approximately constant as the count rate increases. This indicates that the MCR architecture maintains a nearly unchanged upper operating limit even under high-count-rate illumination. For comparison, Fig. 4(b) shows the corresponding measurements using the conventional readout. In this case, the upper boundary of the SDE curves progressively shifts toward lower bias currents as the count rate increases, as highlighted by the red line. The maximum applicable bias current therefore decreases with increasing count rate, indicating a progressive compression of the stable bias-current operating range.

This behavior is consistent with the long electrical memory of the conventional AC-coupled readout. At high count rates, successive detection events occur before the readout circuit has fully recovered from preceding pulses. The resulting charge accumulation in the coupling capacitor produces a count-rate-dependent baseline shift, which perturbs the effective bias condition of the SNSPD. As the count rate increases, this perturbation increasingly restricts the maximum bias current at which the detector can operate stably. In contrast, the substantially shorter electrical memory of the MCR architecture allows the readout circuit to recover more effectively between successive detection events, thereby suppressing cumulative charge accumulation and the associated baseline shift. Consequently, the maximum applicable bias current remains nearly constant over the investigated count-rate range.

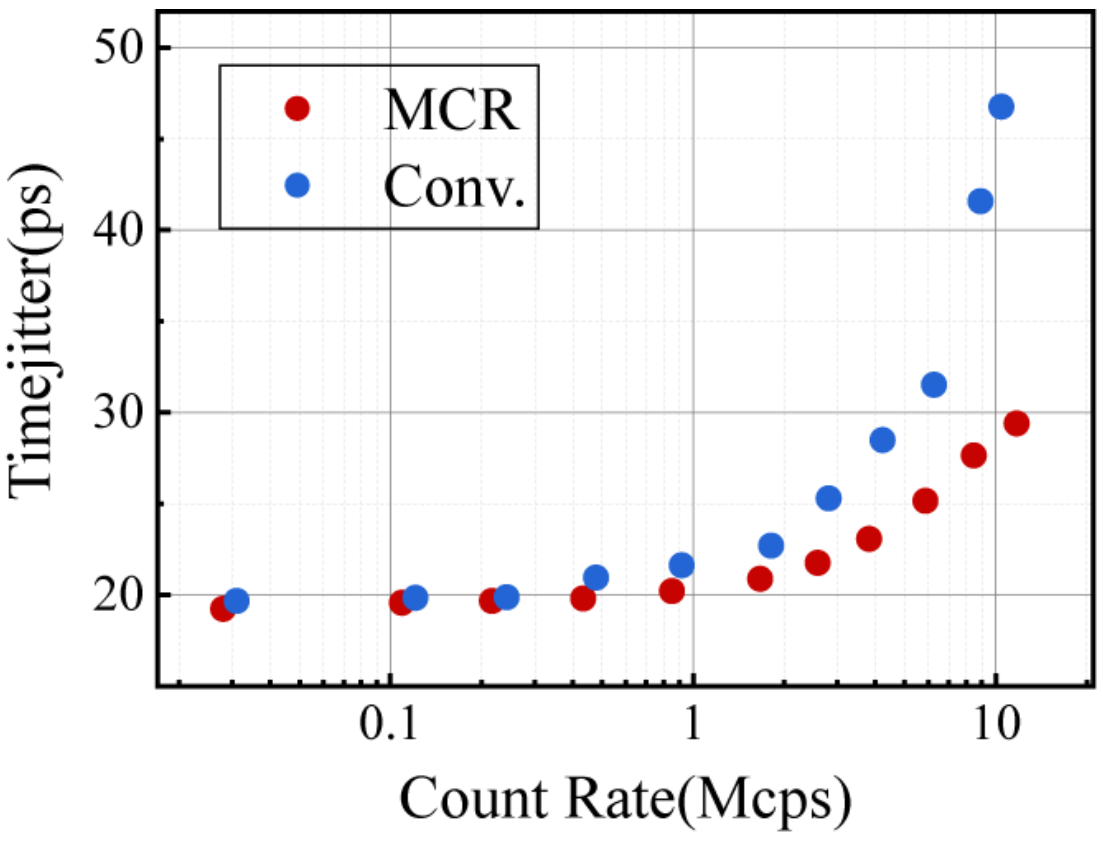

Fig. 5. Timing jitter as a function of count rate for the MCR and conventional readout circuits. The bias current was set to 0.92 times the corresponding maximum applicable bias current at each count rate. The MCR readout exhibits lower timing jitter at high count rates, reaching 29 ps at approximately 10 Mcps, compared with 45 ps for the conventional readout.

To further compare the timing performance of the two readout architectures under high-count-rate operation, we measured the timing jitter as a function of count rate, as shown in Fig. 5. At each count rate, the bias current was set to 0.92 times the corresponding maximum applicable bias current determined from the SDE measurements in Fig. 4. This approach provides a comparable relative operating margin for the two readout configurations while accounting for the count-rate-dependent variation in their maximum applicable bias currents.

As shown in Fig. 5, the MCR readout exhibits a clear advantage in timing performance as the count rate increases. At approximately 10 Mcps, the timing jitter is reduced from approximately 45 ps with the conventional readout to 29 ps with the MCR readout. This improvement is consistent with the suppression of count-rate-dependent baseline fluctuations enabled by the shortened electrical memory of the MCR architecture. By mitigating baseline shifts and fluctuations[18], the MCR readout helps maintain a more stable pulse-detection threshold, thereby reducing the associated timing degradation at high count rates. The timing-jitter measurements were performed using a 20-MHz femtosecond laser. To exclude the contribution of multiphoton-induced secondary peaks, only the single-photon timing peak was fitted in the jitter analysis[30]. The corresponding fitting procedure is provided in the Supplementary Material.

### 3.3. Maximum count rate

To further evaluate the high-count-rate capability enabled by the MCR architecture, we selected a high-speed SNSPD with a kinetic inductance of approximately 200 nH. The MCR circuit parameters were optimized to match the shorter electrical recovery time of this detector, as $C_{tot} = 33pF$, $R_{\mathrm{RL}} = 51\Omega$ and $L_{\mathrm{RL}} = 86\mathrm{nH}$. The representative raw readout waveforms at different count rates are provided in the Supplementary Material.

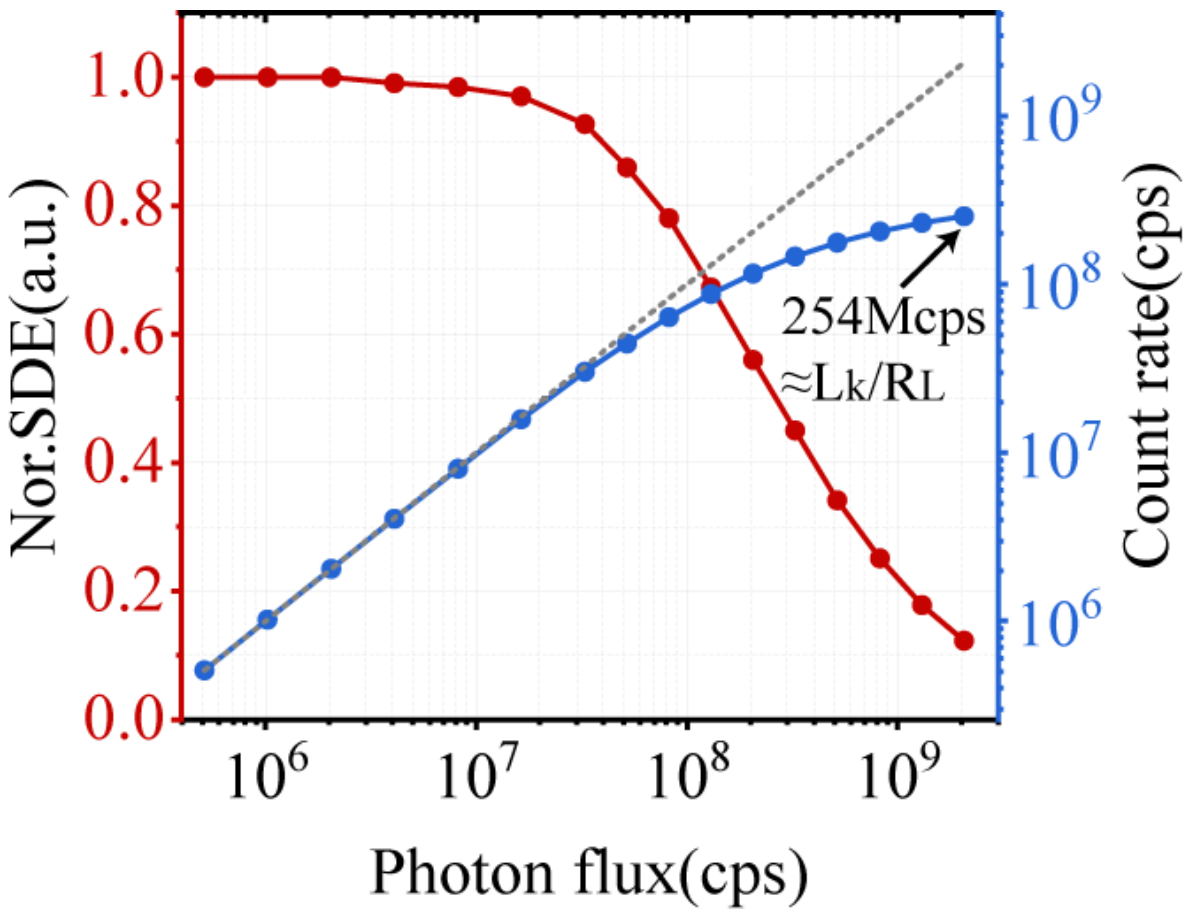

Fig. 6. High-count-rate performance of an SNSPD with a kinetic inductance of approximately 200 nH under the MCR readout. System detection efficiency and measured count rate as functions of the incident photon flux. The MCR readout enables a 3-dB count rate of 130 Mcps and a maximum measured count rate of 254 Mcps.

At such high count rates, conventional counting instruments, including the SR400 and time-tagging systems, may suffer from significant count loss. To avoid this limitation, we directly acquired the raw detector waveforms using a high-speed oscilloscope and determined the count rate through analog threshold discrimination. Figure 6 shows the measured system detection efficiency and count rate as functions of the incident photon flux. With the MCR readout, the detector achieves a 3-dB count rate of 130 Mcps and a maximum measured count rate of 254

Mcps. The maximum measured count rate is close to the characteristic limit estimated from the detector's electrical recovery time. For a kinetic inductance of approximately 200 nH and a 50 Ω load, the characteristic electrical recovery time is approximately 4 ns, corresponding to a count rate on the order of 250 Mcps. The measured maximum count rate of 254 Mcps is therefore comparable to this estimate, indicating that the MCR readout no longer imposes a dominant limitation on the count-rate capability of this detector.

These results further demonstrate the effectiveness of the MCR architecture in high-count-rate operation. By shortening the readout memory while maintaining a well-damped SNSPD bias-current recovery, the MCR circuit suppresses the operating-point compression and premature latching associated with conventional long-memory AC-coupled readout. This allows the high-count-rate capability of the SNSPD to be accessed more fully, bringing the measured performance close to the limit expected from its intrinsic electrical recovery dynamics.

# 4. Conclusion

In this work, we proposed a memory-configurable readout (MCR) architecture for high-count-rate SNSPDs. By reducing the AC-coupling capacitance, the electrical memory time of the readout circuit can be independently configured and substantially shortened, thereby suppressing the charge accumulation and associated baseline shifts that limit conventional long-memory readout circuits at high count rates. To compensate for the underdamped transient response introduced by the reduced capacitance, a series-RL damping branch was incorporated at the SNSPD node. The coupling capacitance and RL branch thus provide complementary design functions: configuring the readout memory time and controlling the transient damping, respectively.

Analytical analysis shows that the RL parameters can be designed ($R_{\mathrm{RL}} = R_L$ and $L_{\mathrm{RL}} = C_{\mathrm{tot}} R_L^2$) to achieve monotonic bias-current recovery without overshoot. Under ideal circuit conditions, the readout-induced poles are canceled by the corresponding zeros introduced by the RL network, leaving the SNSPD bias-current recovery governed by its intrinsic electrical time constant. This establishes that the readout memory time can be shortened without fundamentally altering the intrinsic electrical recovery dynamics of the SNSPD.

Experimental results demonstrate that the MCR architecture preserves the basic detection characteristics and low-count-rate timing performance of the SNSPD, while substantially improving its operating stability at high count rates. In particular, the MCR readout maintains a nearly constant maximum applicable bias current as the count rate increases, in contrast to the pronounced operating-range compression observed with conventional AC-coupled readout. The timing jitter at approximately 10 Mcps is reduced from approximately 45 ps to 29 ps. Furthermore, using a single SNSPD with a kinetic inductance of approximately 200 nH, we demonstrate a maximum measured count rate of 254 Mcps and a 3-dB count rate of 130 Mcps. The maximum measured count rate is comparable to the characteristic limit estimated from the detector's intrinsic electrical recovery time, indicating that the MCR architecture effectively removes the readout circuit as the dominant limitation on the detector's high-count-rate operation.

Beyond improving high-count-rate performance, the MCR architecture also provides additional flexibility in the design of SNSPD readout electronics. The reduced coupling capacitance shifts the lower cutoff frequency of the readout chain upward, relaxing the requirement for kHz-level low-frequency response in conventional AC-coupled readouts. This may facilitate the design and optimization of dedicated RF low-noise amplifiers, including the potential reduction of low-frequency noise contributions. Overall, this work establishes readout memory time as an independent design degree of freedom and provides a circuit-level strategy for matching the temporal response of the readout to the intrinsic recovery dynamics of SNSPDs, offering a practical approach toward high-count-rate, low-jitter single-photon detection.

# CRediT authorship contribution statement

**Dianpeng Wang**: Conceptualization, Methodology, Investigation, Writing – original draft, Writing – review & editing, Formal analysis, Data curation, Visualization. **Jiamin Xiong**: Methodology, Resources, Visualization. **Jia Huang**: Methodology, Resources. **Hao Liu**: Methodology. **Haoji Wang:** Methodology. **Hongxin Xu**: Resources, Methodology. **Huiqin Yu**: Resources. **Lixing You**: Supervision, Writing – review & editing. **Hao Li**: Conceptualization, Supervision, Writing – review & editing.

# Declaration of competing interest

The authors declare that they have no known competing financial interests or personal relationships that could have appeared to influence the work reported in this paper. The authors declare that they have filed a patent application related to the work described in this paper. The application is currently pending.

# Acknowledgments

Quantum Science and Technology – National Science and Technology Major Project (2023ZD0300100); National Natural Science Foundation of China (62401554, U24A20320, 62601786); State Key Laboratory of Materials for Integrated Circuits (SKLJC-Z2026-A03).

# Declaration of generative AI and AI-assisted technologies in the manuscript preparation process

During the preparation of this work the author(s) used DeepSeek-V4 in order to polish and refine the language and expressions of the manuscript. After using this tool/service, the author(s) reviewed and edited the content as needed and take(s) full responsibility for the content of the published article.